\documentclass[aps,prd,preprint,12pt,amsmath,amssymb,superscriptaddress,nofootinbib]{revtex4-2}

\usepackage{graphicx}
\usepackage{bm}
\usepackage{slashed}
\usepackage{hyperref}

\begin{document}

\title{Green's Functions, Effective Lagrangians, and Landau-Modulated Unruh Signatures in Collinear Electromagnetic Fields}

\author{Emerson B. S. Corr\^ea}
\email{ecorreae@ufpa.br}
\affiliation{Faculdade de F\'isica, Universidade Federal do Par\'a -- UFPA, 66075-110, Bel\'em, PA, Brazil}
\affiliation{Programa de P\'os-Gradua\c{c}\~ao em F\'isica -- PPGF, Universidade Federal do Sul e Sudeste do Par\'a -- Unifesspa, 68505-080, Marab\'a, PA, Brazil}

\author{Conrado E. R. Graff}
\email{conradograff@icloud.com}
\affiliation{Programa de P\'os-Gradua\c{c}\~ao em F\'isica -- PPGF, Universidade Federal do Sul e Sudeste do Par\'a -- Unifesspa, 68505-080, Marab\'a, PA, Brazil}

\author{Mateus G. Lima}
\email{mateus.lima@unifesspa.edu.br}
\affiliation{Programa de P\'os-Gradua\c{c}\~ao em F\'isica -- PPGF, Universidade Federal do Sul e Sudeste do Par\'a -- Unifesspa, 68505-080, Marab\'a, PA, Brazil}
\affiliation{Faculdade de F\'isica, Universidade Federal do Sul e Sudeste do Par\'a -- Unifesspa, 68505-080, Marab\'a, PA, Brazil}

\date{\today}

\begin{abstract}

We construct exact four-dimensional Euclidean propagators for Klein--Gordon and Dirac fields immersed in uniform, collinear electric and magnetic backgrounds ($\mathbf{E} \parallel \mathbf{B}$) by applying a hybrid method within the Ritus--Schwinger framework. Using a strictly real gauge potential, we decouple the sectors of the differential equation involving Ritus eigenfunctions into longitudinal and transverse subspaces. Then, we transition to Schwinger's proper-time representation and resum all discrete quantum numbers via Laguerre-polynomial generating functions to derive closed-form, four-dimensional momentum-space proper-time propagators. Finally, from the obtained Green's functions, we compute the one-loop effective Lagrangians. After analytically continuing to physical Minkowski
spacetime, we introduce the nonlinear vacuum response function and demonstrate its inverted statistical
signatures for scalar bosons and Dirac fermions,
characterized by an Unruh-inspired effective temperature
scale. Furthermore, magnetic zero-point energy suppresses the onset of the scalar response. It shifts it toward larger electric fields, exhibiting a mild intermediate-field overshoot before saturation. At the same time, the fermionic Lowest Landau Level sector ($l_{\perp} = 0$, $\sigma_B = -1$) develops a pronounced nonmonotonic peak associated with effective dimensional reduction $(3+1 \rightarrow 1+1)$, before the full Landau-level sum restores the asymptotic four-dimensional plateau in the supercritical electric-field regime.


\end{abstract}

\maketitle

\section{Introduction}

Electromagnetic backgrounds have long served as a natural nonperturbative testing ground for quantum field theory~\cite{DittrichGies2000,Dunne2005}. When external field strengths approach or exceed the critical threshold, the quantum vacuum ceases to act as a passive backstage and behaves as a nonlinear, polarizable medium. This regime gives rise to distinctive nonperturbative phenomena such as vacuum birefringence~\cite{TsaiErber1975} (recently probed through magnetar X-ray polarimetry in Ref.~\cite{Nature2026}), photon splitting~\cite{Adler1971,Hattori2023}, dynamical symmetry breaking~\cite{Gusynin1994,Gusynin1996,MiranskyShovkovy2015}, and spontaneous particle-antiparticle creation~\cite{Schwinger1951,Nikishov1970,KimPage2006,Tanji2009}. These effects span a wide range of physical environments, including relativistic heavy-ion collisions~\cite{Taya2024,Kharzeev2024}, strongly magnetized compact stars~\cite{HardingLai2006}, early-Universe phase transitions~\cite{Grasso2001}, and ultra-intense laser facilities~\cite{Fedotov2023}.

Static electric and magnetic fields reveal complementary aspects of quantum electrodynamics (QED) and quantum chromodynamics (QCD). A uniform electric field pulls virtual particle-antiparticle pairs apart, inducing vacuum instability via quantum tunneling near the Schwinger limit $E_c = m_0^2/e$. Conversely, a pure magnetic field performs no mechanical work and produces no pairs in the vacuum, instead discretizing transverse charged-particle motion into quantized Landau orbits~\cite{Shovkovy2013,Andersen2016}.

When both fields coexist in a collinear configuration ($\mathbf{E} \parallel \mathbf{B}$), the interplay between electric tunneling and magnetic Landau quantization fundamentally reshapes the vacuum response. Beyond serving as a benchmark configuration in strong-field QED, parallel electric and magnetic fields arise naturally in astrophysical environments, most notably in the twisted magnetospheres of magnetars, where longitudinal electric fields sustain magnetospheric currents and initiate electron-positron pair-creation avalanches along ultrastrong magnetic field lines~\cite{KaspiBeloborodov2017}.

Obtaining closed-form Feynman propagators in external backgrounds is a fundamental task in quantum field theory. Comparing complementary analytical strategies, from operator and path-integral techniques to spectral decompositions, reveals both the structure and the reach of each formalism~\cite{Barone2003}. Two classic analytical frameworks have long anchored the construction of these propagators in constant fields: Schwinger's proper-time operator formalism~\cite{Schwinger1951,SchwingerBook,Inagaki2004,Inagaki2005} and Ritus's eigenfunction expansion~\cite{Ritus1972,Ritus1978,Murguia2010,RBEFEmerson2015}. In parallel $\mathbf{E} \parallel \mathbf{B}$ configurations, these backgrounds have been investigated to examine vacuum instability~\cite{Daugherty1976,GavrilovGitman1996}, nonperturbative effective actions~\cite{ChoPak2001,Ferrer2012NPB,Gupta2026EPJC}, and chiral dynamics~\cite{Copinger2018,Wang2018,Cao2020}. However, conventional mode-decomposition treatments express the dynamics in terms of parabolic cylinder functions and leave coordinate-space propagators as unsummed spectral series over longitudinal and transverse quantum numbers.

In an earlier study of four-fermion effective models on toroidal topologies~\cite{CorreaPRD2023}, it was shown that once the coincidence spinor trace is taken at a single spacetime point, the double summation over collinear electric and magnetic levels can be evaluated geometrically in proper time and mapped back into a four-dimensional momentum integral. More recently, a unified Ritus--Schwinger procedure in four-dimensional Euclidean space was developed to solve the full two-point differential equations for both spin-0 and spin-$1/2$ Green's functions via Ritus modes, transition to Schwinger's proper-time representation, and execute the exact Laguerre-polynomial spectral resummation to yield closed-form four-dimensional momentum-space propagators together with their coordinate-dependent Schwinger phases, first for uniform magnetic fields~\cite{CorreaPRD2025} and subsequently for uniform electric fields~\cite{CorreaAOP2026}.

In this work, we extend the hybrid Ritus--Schwinger formulation of Refs.~\cite{Ferrer2015,CorreaRBEF2024} from single-field backgrounds to simultaneous, collinear electric and magnetic fields ($\mathbf{E} \parallel \mathbf{B}$). The present analysis goes beyond the separate-field constructions by treating the electric and magnetic sectors simultaneously within the same hybrid structure and solving the coupled Klein--Gordon and Dirac Green's function equations from first principles. Through the double Laguerre-polynomial resummation, we derive closed-form Green's functions factored by the Schwinger phase $\Phi_{\mathrm{tot}}(u,u')$. Then, from these propagators, we evaluate the exact one-loop effective Lagrangians. Upon analytic continuation to Minkowski spacetime, we obtain a nonlinear vacuum response function $\mathcal{R}_{\mathrm{vac}}$ organized into inverted thermal-form denominators governed by the Unruh-inspired effective scale $T_{\mathrm{eff}} = eE_M/(\pi m_0) = 2T_U$, generalizing the apparent spin-statistics inversion noted in pure electric backgrounds~\cite{Muller1977,HwangKim2009,Volovik2024} without implying a physical thermal-equilibrium state, and demonstrate how transverse Landau quantization and lowest-Landau-level (LLL) dimensional reduction modulate this vacuum response.

The manuscript is organized as follows. In Sec.~\ref{sec:scalar}, we construct the exact charged scalar propagator in parallel $\mathbf{E} \parallel \mathbf{B}$ backgrounds via the hybrid Ritus--Schwinger scheme. In Sec.~\ref{sec:dirac}, we perform the analogous analysis to derive the spinor propagator. In Sec.~\ref{sec:effective_action}, we obtain the one-loop effective Lagrangians and analyze the nonlinear vacuum response. Concluding remarks are summarized in Sec.~\ref{sec:conclusions}, while the Appendix details the spinor trace evaluation. Natural units $\hbar = c = k_B = 1$ are adopted throughout.

\section{Charged Scalar Propagator in Parallel Electric and Magnetic Fields}
\label{sec:scalar}

\subsection{Decoupled Ritus Eigenvalue Problem}

Consider a charged spin-$0$ field of rest mass $m_0$ and electric charge $e > 0$ propagating in four-dimensional Euclidean space parameterized by $u \equiv u^\rho = (\tau, x, y, z)$. Minimal electromagnetic coupling enters through the covariant derivative $D_\mu = \partial_\mu - ieA_\mu^{\mathrm{ext}}$, where $e$ is the charge of the quantum field, and we select the real external four-potential
\begin{equation}
A_\mu^{\mathrm{ext}}(u) = (-zE, 0, xB, 0),
\label{eq:A_ext}
\end{equation}
which generates uniform, collinear electric and magnetic field strengths $F_{\tau z} = -F_{z\tau} = E$ and $F_{xy} = -F_{yx} = B$ oriented along the ${z}$-axis. The scalar Green's function $G(u,u',A)$ satisfies
\begin{equation}
(D_\mu^2 - m_0^2) G(u,u',A) = -\delta^4(u-u'),
\label{eq:KG_Green_eq}
\end{equation}
where
\begin{equation}
D_\mu^2 = \left(\partial_\tau^2 + \partial_z^2 + 2i\,\omega_E \, z \,\partial_\tau - \omega_E^2 z^2\right) + \left(\partial_x^2 + \partial_y^2 - 2i\,\omega_B \,x\,\partial_y - \omega_B^2 x^2\right),
\label{eq:D2_split}
\end{equation}
being $\omega_E \equiv eE$ and $\omega_B \equiv eB$ the positive Euclidean cyclotron scales.

Following Ritus's eigenfunction method, we expand $G(u,u',A)$ over a complete orthonormal set of modes $E_p(u)$ obeying
\begin{equation}
D_\mu^2 E_p(u) = -p^2 E_p(u),
\label{eq:Ritus_eigen}
\end{equation}
together with the closure condition
\begin{equation}
\sum_p dp\, E_p(u) E_p^*(u') = \delta^4(u-u').
\label{eq:Ritus_closure}
\end{equation}
Substituting the spectral decomposition
\begin{equation}
G(u,u',A) = \sum_p dp\, E_p(u) \tilde{G}(p,A) E_p^*(u')
\label{eq:G_spectral}
\end{equation}
into Eq.~(\ref{eq:KG_Green_eq}) immediately yields the algebraic momentum-space Green's function
\begin{equation}
\tilde{G}(p,A) = \frac{1}{p^2 + m_0^2}.
\label{eq:G_mom_alg}
\end{equation}

Since Eq.~(\ref{eq:D2_split}) is independent of $\tau$ and $y$, we adopt the factorized ansatz
\begin{equation}
E_p(u) = \mathcal{N} \exp\big[i(\omega_E \zeta \tau + \omega_B \xi y)\big] Z(z) X(x),
\label{eq:Ep_ansatz}
\end{equation}
where $\zeta, \xi \in \mathbb{R}$ are continuous degeneracy parameters and $\mathcal{N}$ is a normalization factor. Inserting Eq.~(\ref{eq:Ep_ansatz}) into Eq.~(\ref{eq:Ritus_eigen}) decouples the longitudinal and transverse coordinates:
\begin{equation}
\left[\frac{1}{Z(z)}\frac{d^2 Z(z)}{dz^2} - \omega_E^2(z+\zeta)^2\right] + \left[\frac{1}{X(x)}\frac{d^2 X(x)}{dx^2} - \omega_B^2(x-\xi)^2\right] = -p^2.
\label{eq:sep_eq}
\end{equation}
Setting $p^2 = \lambda_\parallel + \lambda_\perp$ yields two independent harmonic-oscillator equations along $z$ and $x$:
\begin{align}
\left[\frac{d^2}{dz^2} - \omega_E^2(z+\zeta)^2 + \lambda_\parallel\right] Z(z) &= 0, \label{eq:osc_z}\\
\left[\frac{d^2}{dx^2} - \omega_B^2(x-\xi)^2 + \lambda_\perp\right] X(x) &= 0. \label{eq:osc_x}
\end{align}
Square-integrable solutions exist only when $\lambda_\parallel = \omega_E(2l_\parallel + 1)$ and $\lambda_\perp = \omega_B(2l_\perp + 1)$ with $l_\parallel, l_\perp = 0, 1, 2, \cdots$, fixing the discrete eigenvalue spectrum
\begin{equation}
p^2 = \omega_E(2l_\parallel + 1) + \omega_B(2l_\perp + 1),
\label{eq:p2_spectrum}
\end{equation}
and the normalized eigenfunctions
\begin{equation}
Z_{l_\parallel}(z) = \omega_E^{1/4} h_{l_\parallel}\!\big[\sqrt{\omega_E}(z+\zeta)\big], \qquad X_{l_\perp}(x) = \omega_B^{1/4} h_{l_\perp}\!\big[\sqrt{\omega_B}(x-\xi)\big],
\label{eq:ZX_hermite}
\end{equation}
where $h_l(s) \equiv (2^l l! \sqrt{\pi})^{-1/2} e^{-s^2/2} H_l(s)$ are the normalized Hermite functions satisfying $\int_{-\infty}^\infty h_l(s)h_{l'}(s)\,ds = \delta_{l,l'}$ and $\sum_{l=0}^\infty h_l(s)h_l(s') = \delta(s-s')$ \cite{Wunsche1998}. Imposing Eq.~(\ref{eq:Ritus_closure}) with the integration measure $\sum_p dp \equiv \sum_{l_\parallel=0}^\infty \sum_{l_\perp=0}^\infty \int_{-\infty}^\infty (\omega_E d\zeta) \int_{-\infty}^\infty (\omega_B d\xi)$ determines $|\mathcal{N}| = (2\pi)^{-1}$, giving
\begin{equation}
E_{p,l_\parallel,l_\perp}(u) = \frac{(\omega_E\omega_B)^{1/4}}{2\pi} \exp\big[i(\omega_E \zeta \tau + \omega_B \xi y)\big] h_{l_\parallel}\!\big[\sqrt{\omega_E}(z+\zeta)\big] h_{l_\perp}\!\big[\sqrt{\omega_B}(x-\xi)\big].
\label{eq:Ep_normalized}
\end{equation}

\subsection{Proper-Time Representation and Double Spectral Resummation}

Substituting Eqs.~(\ref{eq:G_mom_alg}), (\ref{eq:p2_spectrum}), and (\ref{eq:Ep_normalized}) into Eq.~(\ref{eq:G_spectral}) and introducing Schwinger's proper-time parameter via $(p^2 + m_0^2)^{-1} = \int_0^\infty dS\, e^{-S(p^2+m_0^2)}$, the scalar propagator factorizes into longitudinal and transverse spectral sums:
\begin{equation}
G(u,u',A) = \int_0^\infty dS\, \frac{(\omega_E\omega_B)^{3/2}}{(2\pi)^2} e^{-Sm_0^2}\, \mathcal{I}_\parallel(r_\parallel, r_\parallel'; S)\, \mathcal{I}_\perp(r_\perp, r_\perp'; S),
\label{eq:G_factorized_S}
\end{equation}
where
\begin{align}
\mathcal{I}_\parallel(r_\parallel, r_\parallel'; S) &\equiv \sum_{l_\parallel=0}^{\infty} e^{-S\omega_E(2l_\parallel+1)} \int_{-\infty}^{\infty} d\zeta\, e^{i\omega_E\zeta(\tau-\tau')} h_{l_\parallel}\!\big[\sqrt{\omega_E}(z+\zeta)\big] h_{l_\parallel}\!\big[\sqrt{\omega_E}(z'+\zeta)\big], \label{eq:I_par}\\
\mathcal{I}_\perp(r_\perp, r_\perp'; S) &\equiv \sum_{l_\perp=0}^{\infty} e^{-S\omega_B(2l_\perp+1)} \int_{-\infty}^{\infty} d\xi\, e^{i\omega_B\xi(y-y')} h_{l_\perp}\!\big[\sqrt{\omega_B}(x-\xi)\big] h_{l_\perp}\!\big[\sqrt{\omega_B}(x'-\xi)\big]. \label{eq:I_perp}
\end{align}

Completing the squares in the Gaussian exponents over $\zeta$ and $\xi$ by introducing the complex shifts
\begin{equation}
\mathcal{A}_{\parallel} \equiv \frac{(z+z') - i(\tau-\tau')}{2}, \qquad
\mathcal{A}_{\perp} \equiv \frac{(x+x') + i(y-y')}{2},
\end{equation}
performing the reflection $\xi \to -\,\xi$ in Eq.~(\ref{eq:I_perp}), changing variables to $\Theta_{\parallel} = \sqrt{\omega_{E}}(\zeta + \mathcal{A}_{\parallel})$ and $\Theta_{\perp} = \sqrt{\omega_{B}}(\xi + \mathcal{A}_{\perp})$, and applying the Hermite--Laguerre integral identity $\int_{-\infty}^{\infty} d\Theta\, e^{-\Theta^{2}} H_{l}(\Theta+b)H_{l}(\Theta+b') = 2^{l}\sqrt{\pi}\,l!\,L_{l}(-2bb')$, Eqs.~(\ref{eq:I_par}) and~(\ref{eq:I_perp}) become Laguerre-polynomial series:
\begin{align}
\mathcal{I}_\parallel &= \frac{1}{\sqrt{\omega_E}} e^{ie\Phi_\parallel} \sum_{l_\parallel=0}^{\infty} e^{-S\omega_E(2l_\parallel+1)} \exp\!\left[-\frac{\omega_E}{4}\Delta {\bf{r}}^2_{\parallel}\right] L_{l_\parallel}\!\left[\frac{\omega_E}{2}\Delta {\bf{r}}^2_{\parallel}\right], \label{eq:I_par_Lag}\\
\mathcal{I}_\perp &= \frac{1}{\sqrt{\omega_B}} e^{ie\Phi_\perp} \sum_{l_\perp=0}^{\infty} e^{-S\omega_B(2l_\perp+1)} \exp\!\left[-\frac{\omega_B}{4}\Delta {\bf{r}}^2_{\perp}\right] L_{l_\perp}\!\left[\frac{\omega_B}{2}\Delta {\bf{r}}^2_{\perp}\right], \label{eq:I_perp_Lag}
\end{align}
with $\Delta {\bf{r}}^2_{\parallel}\equiv (\tau-\tau')^2 + (z-z')^2$, $\Delta {\bf{r}}^2_{\perp}\equiv (x-x')^2 + (y-y')^2$, and the longitudinal and transverse Schwinger phases
\begin{equation}
\Phi_\parallel = -\frac{E}{2}(z+z')(\tau-\tau'), \qquad \Phi_\perp = \frac{B}{2}(x+x')(y-y').
\label{eq:phases_EB}
\end{equation}

To pass to four-dimensional momentum space, we apply the Hankel--Laguerre integral representation~\cite[Sec.~8.3, Eq.~(3)]{ErdelyiTransformsVol2}
\begin{equation}
\exp\!\left(-\frac{\omega_a}{4}\Delta r_a^2\right) L_{l_a}\!\left(\frac{\omega_a}{2}\Delta r_a^2\right) = \frac{2(-1)^{l_a}}{\omega_a} \int_0^\infty dp_a\, p_a e^{-p_a^2/\omega_a} L_{l_a}\!\left(\frac{2p_a^2}{\omega_a}\right) J_0(p_a \Delta r_a), \qquad a = \parallel, \perp,
\label{eq:Hankel_Lag}
\end{equation}
to Eqs.~(\ref{eq:I_par_Lag}) and (\ref{eq:I_perp_Lag}), where $\omega_\parallel \equiv \omega_E$, $\omega_\perp \equiv \omega_B$, $p_\parallel = \sqrt{p_\tau^2 + p_z^2} $ and $p_\perp = \sqrt{p_x^2 + p_y^2}$. Then, we can rewrite these equations in a compact form, namely
\begin{align}
\mathcal{I}_a &= \frac{2}{\sqrt{\omega^3_a}} e^{ie\Phi_a} \sum_{{l_a}=0}^{\infty} e^{-S\omega_a(2{l_a}+1)} \,(-1)^{{l_a}}\,\int_0^\infty dp_a\, p_a e^{-p_a^2/\omega_a} L_{l_a}\!\left(\frac{2p_a^2}{\omega_a}\right) J_0(p_a \Delta r_a)
\label{eq:I_a}
\end{align}

Now using the standard generating function of the Laguerre polynomials~\cite[Sec.~10.12, Eq.~(17)]{ErdelyiVol2},
\begin{equation}
\sum_{{l_a}=0}^{\infty} w^{l_a} L_{l_a}(\eta) = \frac{1}{1-w}\exp\!\left(-\frac{\eta w}{1-w}\right), \qquad |w| < 1,
\label{eq:Lag_gen_std}
\end{equation}
in Eq.~(\ref{eq:I_a}), with $w = -e^{-2\omega_a S}$ and $\eta = 2p_a^2/\omega_a$, the discrete summation over $l_a$ evaluates in closed form to
\begin{equation}
\sum_{{l_a}=0}^{\infty} \big(-e^{-2\omega_a S}\big)^{l_a} L_{l_a}\!\left(\frac{2p_a^2}{\omega_a}\right) = \frac{e^{\omega_a S}}{2\cosh(\omega_a S)} \exp\!\left[\frac{p_a^2}{\omega_a}\big(1 - \tanh(\omega_a S)\big)\right].
\label{eq:Lag_gen}
\end{equation}
Replacing Eq.~(\ref{eq:Lag_gen}) into Eq.~(\ref{eq:I_a}), and writing $J_0(p_a \Delta r_a) = \frac{1}{2\pi}\int_0^{2\pi} d\varphi\, e^{ip_a \Delta r_a \cos\varphi}$, we get 
\begin{align}
\mathcal{I}_\parallel &= 2\pi \frac{e^{ie\Phi_\parallel}}{\omega_E^{3/2}\cosh(\omega_E S)} \int \frac{dp_\tau}{2\pi}\frac{dp_z}{2\pi} e^{i\left({\bf{p}}_\parallel \cdot \Delta {\bf{r}}_{\parallel}\right)} \exp\!\left[-\,p^{2}_{\parallel}\frac{\tanh(\omega_E S)}{\omega_E}\right], \label{eq:I_par_cart}\\
\mathcal{I}_\perp &= 2\pi \frac{e^{ie\Phi_\perp}}{\omega_B^{3/2}\cosh(\omega_B S)} \int \frac{dp_x}{2\pi}\frac{dp_y}{2\pi} e^{i\left({\bf{p}}_\perp \cdot \Delta {\bf{r}}_{\perp}\right)} \exp\!\left[-\,p^2_\perp\frac{\tanh(\omega_B S)}{\omega_B}\right]. \label{eq:I_perp_cart}
\end{align}

Finally, inserting Eqs.~(\ref{eq:I_par_cart}) and (\ref{eq:I_perp_cart}) into Eq.~(\ref{eq:G_factorized_S}), the prefactors $(2\pi)^2$ and $(\omega_E\omega_B)^{3/2}$ cancel out identically, yielding the closed-form proper-time scalar propagator:
\begin{align}
G(u,u',A) &= \exp\big[ie\Phi_{\mathrm{tot}}(u,u')\big] \int_0^\infty dS \int \frac{d^4p}{(2\pi)^4} \frac{e^{ip\cdot(u-u')}}{\cosh(\omega_E S)\cosh(\omega_B S)} \nonumber\\
&\quad \times \exp\left\{ -S\left[ (p_\tau^2+p_z^2)\frac{\tanh(\omega_E S)}{\omega_E S} + (p_x^2+p_y^2)\frac{\tanh(\omega_B S)}{\omega_B S} + m_0^2 \right] \right\},
\label{eq:G_final}
\end{align}
where
\begin{equation}
\Phi_{\mathrm{tot}}(u,u') \equiv \Phi_\parallel + \Phi_\perp = -\frac{E}{2}(z+z')(\tau-\tau') + \frac{B}{2}(x+x')(y-y')
\label{eq:Phi_tot}
\end{equation}
is the total Schwinger phase.

\section{Dirac Propagator in Parallel Electric and Magnetic Fields}
\label{sec:dirac}

\subsection{Spinor Ritus Basis and Auxiliary Green's Function}

For a charged spin-$1/2$ Dirac field of mass $m_0$ in the gauge background (\ref{eq:A_ext}), the Euclidean propagator $\mathbb{S}(u,u',A)$ satisfies
\begin{equation}
(\slashed{D} + im_0) \mathbb{S}(u,u',A) = \mathbb{I}_4 \delta^4(u-u'),
\label{eq:Dirac_eq}
\end{equation}
with $\slashed{D} = \gamma_\mu D_\mu$ and Euclidean Dirac matrices given by \cite{Correa2022}
\begin{equation}
\gamma_\tau = -i\begin{pmatrix} 0_2 & \mathbb{I}_2 \\ \mathbb{I}_2 & 0_2 \end{pmatrix}, \qquad \gamma_j = \begin{pmatrix} 0_2 & -\sigma_j \\ \sigma_j & 0_2 \end{pmatrix}, \quad (j = 1, 2, 3),
\label{eq:gammas}
\end{equation}
which obey $\{\gamma_\mu, \gamma_\nu\} = -2\delta_{\mu\nu}$. Because $[\slashed{D}^2, \slashed{D}] = 0$, we introduce an auxiliary second-order Green's function $\mathbb{G}(u,u',A)$ via
\begin{equation}
\mathbb{S}(u,u',A) = (\slashed{D} - im_0)\mathbb{G}(u,u',A), \qquad (\slashed{D}^2 + m_0^2)\mathbb{G}(u,u',A) = \mathbb{I}_4\delta^4(u-u').
\label{eq:G_aux_eq}
\end{equation}
Using $[D_\mu, D_\nu] = -ieF_{\mu\nu}$, the quadratic Dirac operator takes the diagonal spin-coupled form
\begin{equation}
\slashed{D}^2 = -D_\mu^2 + \omega_E \Sigma_E + \omega_B \Sigma_B,
\label{eq:Dslash2}
\end{equation}
where $D_\mu^2$ is given by Eq.~(\ref{eq:D2_split}) and the longitudinal and transverse spin matrices are
\begin{equation}
\Sigma_E \equiv \tilde{\mathbb{I}}_2 \otimes \sigma_z = \operatorname{diag}(-1, 1, 1, -1), \qquad
\Sigma_B \equiv -\mathbb{I}_2 \otimes \sigma_z = \operatorname{diag}(-1, 1, -1, 1),
\label{eq:Sigma_defs}
\end{equation}
with $\tilde{\mathbb{I}}_2 = \mathrm{diag}(-1,1)$.

Since $[\Sigma_{E},\Sigma_{B}]=0$, the matrix-valued Ritus spinor eigenfunctions factorize into the scalar modes~\eqref{eq:Ep_normalized} multiplied by the commuting diagonal spin projectors $\Xi_{\sigma_{E}}$ and $\Xi_{\sigma_{B}}$:
\begin{equation}
\mathbb{E}_{p,\sigma_{E},\sigma_{B}}(u) = E_{p,l_{\parallel},l_{\perp}}(u)\,\Xi_{\sigma_{E}}\Xi_{\sigma_{B}},
\label{eq:Ritus_spinor}
\end{equation}
where the diagonal $4\times 4$ spin matrices are defined explicitly by
\begin{align}
\Xi_{\sigma_{E}} &\equiv \mathrm{diag}(\delta_{-1,\sigma_{E}}, \delta_{1,\sigma_{E}}, \delta_{1,\sigma_{E}}, \delta_{-1,\sigma_{E}}), \nonumber\\
\Xi_{\sigma_{B}} &\equiv \mathrm{diag}(\delta_{-1,\sigma_{B}}, \delta_{1,\sigma_{B}}, \delta_{-1,\sigma_{B}}, \delta_{1,\sigma_{B}}),
\label{eq:Xi_def}
\end{align}
with $\sigma_{E}, \sigma_{B} = \pm 1$. These projectors satisfy the eigenvalue and completeness relations
\begin{align}
\Sigma_{E}\Xi_{\sigma_{E}} &= \sigma_{E}\Xi_{\sigma_{E}}, \qquad \Sigma_{B}\Xi_{\sigma_{B}} = \sigma_{B}\Xi_{\sigma_{B}}, \nonumber\\
\sum_{\sigma_{E},\sigma_{B}=\pm 1} &(\Xi_{\sigma_{E}}\Xi_{\sigma_{B}})(\Xi_{\sigma_{E}}\Xi_{\sigma_{B}})^{\dagger} = \mathbb{I}_{4}.
\label{eq:Xi_props}
\end{align}
Expanding $\mathbb{G}(u,u',A)$ in the basis~\eqref{eq:Ritus_spinor}, in an analogous way as done in Eq.~\eqref{eq:G_spectral}, yields the momentum-space auxiliary propagator
\begin{equation}
\tilde{\mathbb{G}}(p,A) = \frac{1}{p^2 + m_0^2 + \omega_E \Sigma_E + \omega_B \Sigma_B}.
\label{eq:G_aux_mom}
\end{equation}

\subsection{Proper-Time Representation of the Dirac Propagator}

Introducing Schwinger's proper-time representation in Eq.~(\ref{eq:G_aux_mom}) and carrying out the exact Laguerre resummation over $(l_\parallel, l_\perp)$ as in Sec.~\ref{sec:scalar}, we obtain the coordinate-space auxiliary propagator:
\begin{align}
\mathbb{G}(u,u',A) &= \exp\big[ie\Phi_{\mathrm{tot}}(u,u')\big] \int_0^\infty dS \int \frac{d^4p}{(2\pi)^4} \frac{e^{ip\cdot(u-u')}}{\cosh(\omega_E S)\cosh(\omega_B S)} \nonumber\\
&\quad \times \exp\left\{ -S\left[ (p_\tau^2+p_z^2)\frac{\tanh(\omega_E S)}{\omega_E S} + (p_x^2+p_y^2)\frac{\tanh(\omega_B S)}{\omega_B S} \right] \right\} \nonumber\\
&\quad \times \exp\big[-S(m_0^2 + \omega_E\Sigma_E + \omega_B\Sigma_B)\big].
\label{eq:G_aux_S}
\end{align}

Applying $(\slashed{D} - im_0)$ to Eq.~(\ref{eq:G_aux_S}) according to Eq.~(\ref{eq:G_aux_eq}) gives
\begin{align}
\mathbb{S}(u,u',A) &= \exp\big[ie\Phi_{\mathrm{tot}}(u,u')\big] \int_0^\infty dS \int \frac{d^4p}{(2\pi)^4} \frac{e^{ip\cdot(u-u')}}{\cosh(\omega_E S)\cosh(\omega_B S)} \nonumber\\
&\quad \times \left\{ i\slashed{p} - im_0 - i\frac{\omega_E}{2}\big[\gamma_\tau(z-z') - \gamma_z(\tau-\tau')\big] - i\frac{\omega_B}{2}\big[\gamma_x(y-y') - \gamma_y(x-x')\big] \right\} \nonumber\\
&\quad \times \exp\left\{ -S\left[ (p_\tau^2+p_z^2)\frac{\tanh(\omega_E S)}{\omega_E S} + (p_x^2+p_y^2)\frac{\tanh(\omega_B S)}{\omega_B S} \right] \right\} \nonumber\\
&\quad \times \exp\big[-S(m_0^2 + \omega_E\Sigma_E + \omega_B\Sigma_B)\big].
\label{eq:S_step1}
\end{align}

To handle the explicit coordinate differences in favor of momentum factors in Eq.~\eqref{eq:S_step1}, we use the Gaussian derivative identity for each Euclidean momentum coordinate $p_\rho =(p_\parallel,p_\perp)$, where $p_\parallel=(p_\tau,p_z)$ and $p_\perp=(p_x,p_y)$
\begin{align}
&\frac{d}{dp_{\rho}}\!\left\{ e^{i p \cdot (u-u')} \exp\!\left[-\frac{p^{2}}{\omega_{a}}\tanh(\omega_{a}S)\right] \right\}
= \nonumber \\
&\left[i(u_{\rho}-u'_{\rho}) - \frac{2p_{\rho}}{\omega_{a}}\tanh(\omega_{a}S)\right]
e^{i p \cdot (u-u')} \exp\!\left[-\frac{p^{2}}{\omega_{a}}\tanh(\omega_{a}S)\right],
\label{eq:gauss_deriv_rho}
\end{align}
being, again $a = \parallel, \perp$.

Integrating Eq.~\eqref{eq:gauss_deriv_rho} over $-\infty \le p_{\rho} \le +\infty$ and noting that the boundary contributions vanish due to Gaussian damping $\exp(-p^{2})$, we obtain the single-component integral replacement
\begin{align}
&\int_{-\infty}^{+\infty}\frac{dp_{\rho}}{2\pi}\,[i(u_{\rho}-u'_{\rho})]\,e^{i p \cdot (u-u')}
\exp\!\left[-\frac{p^{2}}{\omega_{a}}\tanh(\omega_{a}S)\right]
= \nonumber \\
&\int_{-\infty}^{+\infty}\frac{dp_{\rho}}{2\pi}\,\frac{2p_{\rho}}{\omega_{a}}\tanh(\omega_{a}S)\,
e^{i p \cdot (u-u')} \exp\!\left[-\frac{p^{2}}{\omega_{a}}\tanh(\omega_{a}S)\right],
\label{eq:gauss_rep_rho}
\end{align}
where there is no summation over $\rho$.

Furthermore, expanding the commuting spin matrix exponentials in a power series using the property $\Sigma_{a}^{2} = \mathbb{I}_{4}$ (with $\Sigma_{\parallel} \equiv \Sigma_{E}$, $\Sigma_{\perp} \equiv \Sigma_{B}$), we obtain
\begin{align}
\exp(-\omega_{a}S\Sigma_{a}) &= \sum_{n=0}^{\infty} \frac{(-\omega_{a}S\Sigma_{a})^{n}}{n!} \nonumber\\
&= \mathbb{I}_{4}\sum_{k=0}^{\infty} \frac{(\omega_{a}S)^{2k}}{(2k)!} - \Sigma_{a}\sum_{k=0}^{\infty} \frac{(\omega_{a}S)^{2k+1}}{(2k+1)!} \nonumber\\
&= \mathbb{I}_{4}\cosh(\omega_{a}S) - \Sigma_{a}\sinh(\omega_{a}S).
\label{eq:spin_exp_expansion}
\end{align}

Substituting Eqs.~(\ref{eq:gauss_rep_rho}) and (\ref{eq:spin_exp_expansion}) into Eq.~(\ref{eq:S_step1}) yields the exact four-dimensional Dirac propagator:
\begin{align}
\mathbb{S}(u,u',A) &= \exp\big[ie\Phi_{\mathrm{tot}}(u,u')\big] \int_0^\infty dS \int \frac{d^4p}{(2\pi)^4} e^{ip\cdot(u-u')} \nonumber\\
&\quad \times \exp\left\{ -S\left[ (p_\tau^2+p_z^2)\frac{\tanh(\omega_E S)}{\omega_E S} + (p_x^2+p_y^2)\frac{\tanh(\omega_B S)}{\omega_B S} + m_0^2 \right] \right\} \nonumber\\
&\quad \times \Big\{ i\slashed{p} - im_0 - (\gamma_\tau p_z - \gamma_z p_\tau)\tanh(\omega_E S) - (\gamma_x p_y - \gamma_y p_x)\tanh(\omega_B S) \Big\} \nonumber\\
&\quad \times \big[\mathbb{I}_4 - \Sigma_E\tanh(\omega_E S)\big] \big[\mathbb{I}_4 - \Sigma_B\tanh(\omega_B S)\big].
\label{eq:S_final}
\end{align}
Taking $\omega_E \to 0$ or $\omega_B \to 0$ smoothly recovers the pure magnetic~\cite{MiranskyShovkovy2015,CorreaPRD2025} and pure electric propagators~\cite{CorreaAOP2026}, respectively.
\section{Effective Lagrangians and Landau-Modulated Responses}
\label{sec:effective_action}

\subsection{Coincidence Limit and Renormalized Effective Lagrangians}

In Euclidean space, the one-loop effective Lagrangians for the charged scalar and Dirac fields are determined from the coincidence limits ($u \to u'$) of the propagators (\ref{eq:G_final}) and (\ref{eq:S_final}) through the mass-derivative relations \cite{Elmfors1993,CorreaPRD2023,CorreaAOP2026}
\begin{equation}
\frac{\partial \mathcal{L}_{\mathrm{eff}}^B}{\partial m_0^2} = i^2\lim_{u\to u'} G(u,u',A), \qquad \frac{\partial \mathcal{L}_{\mathrm{eff}}^D}{\partial m_0} = i \lim_{u\to u'} \mathrm{Tr}\big[\mathbb{S}(u,u',A)\big],
\label{eq:mass_flow}
\end{equation}
where $\Phi_{\mathrm{tot}}(u,u) = 0$ and $\mathrm{Tr}$ denotes the trace over $4\times 4$ spinor indices. As shown explicitly in the Appendix, all momentum-linear and off-diagonal spinor terms in Eq.~(\ref{eq:S_final}) have zero trace, leaving $\mathrm{Tr}[\mathcal{M}(p,S)] = -4im_0$. 

Integrating Eq.~(\ref{eq:mass_flow}) over $m_0^2$ and $m_0$, respectively (with mass-independent integration constants set to zero), yields
\begin{align}
\mathcal{L}_{\mathrm{eff}}^B &= \int_0^\infty \frac{dS}{S} \frac{e^{-Sm_0^2}}{\cosh(\omega_E S)\cosh(\omega_B S)} \int \frac{d^4p}{(2\pi)^4} \exp\left\{ -S\left[ (p_\tau^2+p_z^2)\frac{\tanh(\omega_E S)}{\omega_E S} + (p_x^2+p_y^2)\frac{\tanh(\omega_B S)}{\omega_B S} \right] \right\}, \label{eq:LB_int_p}\\
\mathcal{L}_{\mathrm{eff}}^D &= -2 \int_0^\infty \frac{dS}{S} e^{-Sm_0^2} \int \frac{d^4p}{(2\pi)^4} \exp\left\{ -S\left[ (p_\tau^2+p_z^2)\frac{\tanh(\omega_E S)}{\omega_E S} + (p_x^2+p_y^2)\frac{\tanh(\omega_B S)}{\omega_B S} \right] \right\}. \label{eq:LD_int_p}
\end{align}
Evaluating the Gaussian momentum integrals,
\begin{align}
\int \frac{dp_\tau dp_z}{(2\pi)^2} \exp\!\left[-(p_\tau^2+p_z^2)\frac{\tanh(\omega_E S)}{\omega_E}\right] &= \frac{\omega_E}{4\pi \tanh(\omega_E S)}, \nonumber \\
\int \frac{dp_x dp_y}{(2\pi)^2} \exp\!\left[-(p_x^2+p_y^2)\frac{\tanh(\omega_B S)}{\omega_B}\right] &= \frac{\omega_B}{4\pi \tanh(\omega_B S)},
\label{eq:mom_gaussians}
\end{align}
we obtain the one-loop Euclidean effective Lagrangians as explicit functions of $E$ and $B$:
\begin{align}
\mathcal{L}_{\mathrm{eff}}^B&= \frac{1}{16\pi^2} \int_0^\infty \frac{dS}{S^3} e^{-Sm_0^2} \left[ \frac{eES}{\sinh(eES)} \frac{eBS}{\sinh(eBS)} \right], \label{eq:LB_EB}\\
\mathcal{L}_{\mathrm{eff}}^D &= -\frac{1}{8\pi^2} \int_0^\infty \frac{dS}{S^3} e^{-Sm_0^2} \left[ \frac{eES}{\tanh(eES)} \frac{eBS}{\tanh(eBS)} \right]. \label{eq:LD_EB}
\end{align}

Expanding the bracketed factors around the ultraviolet singularity $S \to 0$ gives $1 - \frac{e^2 S^2}{6}(E^2 + B^2) + \mathcal{O}(S^4)$ for scalar bosons and $1 + \frac{e^2 S^2}{3}(E^2 + B^2) + \mathcal{O}(S^4)$ for Dirac fermions. After incorporating the appropriate counterterms \cite{Schwinger1951,Elmfors1995,CorreaPRD2023} and performing the analytic continuation to physical Minkowski spacetime by setting $E \to -iE_M$~\cite{Endrodi2026}, we arrive at the renormalized effective Lagrangians:
\begin{align}
\mathcal{L}_{\mathrm{eff}}^{B(\mathrm{Ren})} &= \frac{1}{16\pi^2} \int_0^\infty \frac{dS}{S^3} e^{-Sm_0^2} \left\{ (eE_M S)\csc(eE_M S)\frac{eBS}{\sinh(eBS)} - 1 - \frac{e^2 S^2}{6}(E_M^2 - B^2) \right\}, \label{eq:LB_Mink}\\
\mathcal{L}_{\mathrm{eff}}^{D(\mathrm{Ren})} &= -\frac{1}{8\pi^2} \int_0^\infty \frac{dS}{S^3} e^{-Sm_0^2} \left\{ (eE_M S)\cot(eE_M S)\frac{eBS}{\tanh(eBS)} - 1 + \frac{e^2 S^2}{3}(E_M^2 - B^2) \right\}. \label{eq:LD_Mink}
\end{align}
Both expressions are now finite in the ultraviolet limit $S \to 0$ and provide the exact starting point for analyzing the nonperturbative vacuum decay and nonlinear response functions in the next subsection.
\subsection{Nonlinear Vacuum Response Function and Landau-Level Decomposition}

Because $\sinh(eBS)$ and $\tanh(eBS)$ are strictly positive for $S\in(0,\infty)$, the pole structure of the renormalized effective Lagrangians in Eqs.~(51) and (52) is governed exclusively by the electric singularities $S_{n}=n\pi/(eE_{M})$ ($n=1,2,\cdots$). Implementing the causal prescription $S_{n}\rightarrow S_{n}-i\epsilon$ and applying the Sokhotski-Plemelj theorem to $\csc(eE_{M}S)$ and $\cot(eE_{M}S)$ yields the Schwinger-Nikishov imaginary parts~\cite{Schwinger1951,Nikishov1970,KimPage2006}:
\begin{align}
\operatorname{Im}\!\left[\mathcal{L}_{\mathrm{eff}}^{B(\mathrm{Ren})}\right] &= -\frac{e^{2}E_{M}B}{16\pi^{2}}\sum_{n=1}^{\infty}\frac{(-1)^{n}}{n}\operatorname{csch}\!\left(\frac{n\pi B}{E_{M}}\right)\exp\!\left(-\frac{n\pi m_{0}^{2}}{eE_{M}}\right), \label{eq:ImLB} \\
\operatorname{Im}\!\left[\mathcal{L}_{\mathrm{eff}}^{D(\mathrm{Ren})}\right] &= \frac{e^{2}E_{M}B}{8\pi^{2}}\sum_{n=1}^{\infty}\frac{1}{n}\coth\!\left(\frac{n\pi B}{E_{M}}\right)\exp\!\left(-\frac{n\pi m_{0}^{2}}{eE_{M}}\right). \label{eq:ImLD}
\end{align}

To quantify how the quantum vacuum responds nonlinearly to variations in the electric field strength, we introduce the nonlinear vacuum response function
\begin{equation}
\mathcal{R}_{\mathrm{vac}}(E_{M},B) \equiv \frac{\partial^{2}\operatorname{Im}\!\left[\mathcal{L}_{\mathrm{eff}}^{(\mathrm{Ren})}\right]}{\partial(eE_{M})^{2}}. \label{eq:Rvac_def}
\end{equation}
Differentiating Eqs.~(\ref{eq:ImLB}) and (\ref{eq:ImLD}) twice with respect to $eE_{M}$ directly provides the Schwinger pole representation:
\begin{align}
\mathcal{R}_{\mathrm{vac}}^{B}(E_{M},B) &= -\frac{eB}{16(eE_{M})^{3}}\sum_{n=1}^{\infty}(-1)^{n}n\operatorname{csch}\!\left(\frac{n\pi B}{E_{M}}\right)e^{-n\pi m_{0}^{2}/(eE_{M})} \nonumber \\
&\quad \times \left[m_{0}^{4}+2eBm_{0}^{2}\coth\!\left(\frac{n\pi B}{E_{M}}\right)+(eB)^{2}\left(1+2\operatorname{csch}^{2}\!\left(\frac{n\pi B}{E_{M}}\right)\right)\right], \label{eq:RvacB_pole} \\
\mathcal{R}_{\mathrm{vac}}^{D}(E_{M},B) &= \frac{eB}{8(eE_{M})^{3}}\sum_{n=1}^{\infty}n\,e^{-n\pi m_{0}^{2}/(eE_{M})} \nonumber \\
&\quad \times \left[m_{0}^{4}\coth\!\left(\frac{n\pi B}{E_{M}}\right)+2eBm_{0}^{2}\operatorname{csch}^{2}\!\left(\frac{n\pi B}{E_{M}}\right)+2(eB)^{2}\coth\!\left(\frac{n\pi B}{E_{M}}\right)\operatorname{csch}^{2}\!\left(\frac{n\pi B}{E_{M}}\right)\right]. \label{eq:RvacD_pole}
\end{align}

While Eqs.~(\ref{eq:RvacB_pole}) and (\ref{eq:RvacD_pole}) are suited for evaluating the weak-electric tail ($eE_{M}\ll m_{0}^{2}$), the physical role of magnetic quantization becomes transparent upon decomposing the transverse factors into Landau levels. Expanding the hyperbolic functions in Eqs.~(\ref{eq:ImLB}) and (\ref{eq:ImLD}) over the orbital Landau index $l_{\perp}=0,1,2,\dots$ and the magnetic spin projection $\sigma_{B}=\pm 1$,
\begin{align*}
\operatorname{csch}(x) &= 2\sum_{l_{\perp}=0}^{\infty}e^{-(2l_{\perp}+1)x}, \\
\coth(x) &= \sum_{l_{\perp}=0}^{\infty}\sum_{\sigma_{B}=\pm 1}e^{-(2l_{\perp}+1+\sigma_{B})x},
\end{align*}
recasts each Schwinger term as a superposition of exponentials $eE_{M}\exp\!\left[-n\pi M_{B}^{2}/(eE_{M})\right]$ and $eE_{M}\exp\!\left[-n\pi M_{D}^{2}/(eE_{M})\right]$, governed by the effective Landau-level squared masses
\begin{align}
M_{B}^{2} (l_{\perp}) &= m_{0}^{2}+(2l_{\perp}+1)eB, \label{eq:M2B} \\
M_{D}^{2} (l_{\perp},\sigma_{B}) &= m_{0}^{2}+(2l_{\perp}+1+\sigma_{B})eB. \label{eq:M2D}
\end{align}
Equation~(\ref{eq:M2B}) reflects the purely orbital Landau spectrum of scalar bosons, whereas Eq.~(\ref{eq:M2D}) explicitly separates the orbital contribution ($2l_{\perp}+1$) from the magnetic spin-coupling term ($\sigma_{B}=\pm 1$) in the Dirac sector. Applying the identity $\partial_{(eE_{M})}^{2}\!\left[(eE_{M})e^{-n\pi M^{2}/(eE_{M})}\right]=\left[n^{2}\pi^{2}M^{4}/(eE_{M})^{3}\right]e^{-n\pi M^{2}/(eE_{M})}$, interchanging the summation order, and evaluating the resulting series $\sum_{n=1}^{\infty}(\mp 1)^{n-1}n\,q^{n}=q/(1\pm q)^{2}$ for $q=e^{-\pi M^{2}/(eE_{M})}<1$ yields
\begin{align}
\mathcal{R}_{\mathrm{vac}}^{B}(E_{M},B) &= \frac{eB}{32(eE_{M})^{3}}\sum_{l_{\perp}=0}^{\infty}M_{B}^{4}\operatorname{sech}^{2}\!\left(\frac{\pi M_{B}^{2}}{2eE_{M}}\right)
 \nonumber \\
&=\frac{eB}{8(eE_{M})^{3}}\sum_{l_{\perp}=0}^{\infty}M_{B}^{4}\frac{e^{M_{B}/T_{\mathrm{eff}}^{(B)}}}{\left(e^{M_{B}/T_{\mathrm{eff}}^{(B)}}+1\right)^{2}}, \label{eq:RvacB_LL} 
\end{align}
and,
\begin{align}
\mathcal{R}_{\mathrm{vac}}^{D}(E_{M},B) &= \frac{eB}{32(eE_{M})^{3}}\sum_{l_{\perp}=0}^{\infty}\sum_{\sigma_{B}=\pm 1}M_{D}^{4}\operatorname{csch}^{2}\!\left(\frac{\pi M_{D}^{2}}{2eE_{M}}\right), \nonumber \\
&= \frac{eB}{8(eE_{M})^{3}}\sum_{l_{\perp}=0}^{\infty}\sum_{\sigma_{B}=\pm 1}M_{D}^{4}\frac{e^{M_{D}/T_{\mathrm{eff}}^{(D)}}}{\left(e^{M_{D}/T_{\mathrm{eff}}^{(D)}}-1\right)^{2}}. \label{eq:RvacD_LL}
\end{align}

Equations~(\ref{eq:RvacB_LL}) and (\ref{eq:RvacD_LL}) show that transverse Landau quantization decomposes the four-dimensional nonlinear vacuum response into a discrete tower of inverted thermal-form functions [$\operatorname{sech}^{2}$ (Fermi-Dirac-like) for scalar bosons and $\operatorname{csch}^{2}$ (Bose-Einstein-like) for Dirac fermions], each controlled by a level-dependent Unruh-inspired effective scale~\cite{Volovik2024,Unruh1976}:
\begin{equation}
T_{\mathrm{eff}}^{(B)} = \frac{eE_{M}}{\pi M_{B}} = 2T_{U}^{(B)}, \qquad
T_{\mathrm{eff}}^{(D)} = \frac{eE_{M}}{\pi M_{D}} = 2T_{U}^{(D)}.
\end{equation}
These hyperbolic distributions emerge purely as analytical properties of the resummed proper-time kernel rather than from a physical thermal-equilibrium state.

\begin{figure}
\centering
\includegraphics[{width=8.10cm}]{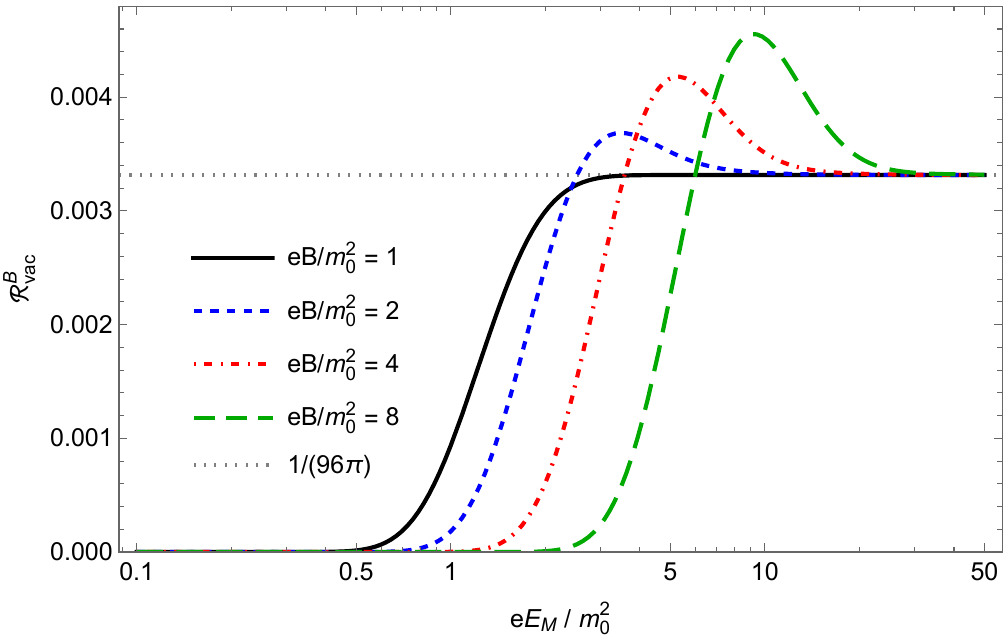}
\includegraphics[{width=8.10cm}]{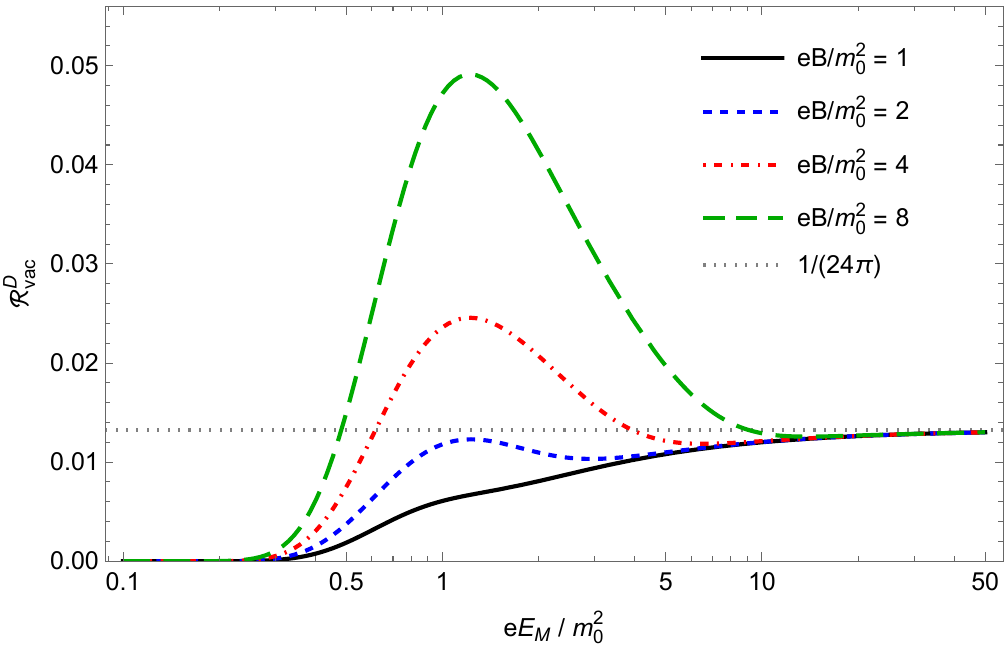} \\
\caption{Nonlinear vacuum response function $\mathcal{R}_{\mathrm{vac}}(E_M, B)$ as a function of the normalized electric field $eE_M/m_0^2$ for magnetic field strengths $eB/m_0^2 = 1, 2, 4,$ and $8$. (Left panel) Charged scalar bosons [Eq.~(\ref{eq:RvacB_LL})], showing the magnetic-zero-point suppression, $M_{B}^2 (0) = m_0^2 + eB$, of the weak-electric tunneling onset and the overshoot above the asymptotic plateau before saturation. (Right panel) Dirac fermions [Eq.~(\ref{eq:RvacD_LL})], exhibiting a universal weak-field onset governed by the gapless lowest-Landau-level mode $M_{D}^2 (0,-1) = m_0^2$ and a pronounced nonmonotonic peak above the ceiling $1/(24\pi)$ for $eB/m_0^2 \ge 2.16$. In both panels, the horizontal dotted lines denote the universal four-dimensional asymptotic plateaus $1/(96\pi)$ and $1/(24\pi)$ reached in the supercritical regime $eE_M \gg eB, m_0^2$.}
\label{1}
\end{figure}

Figure~\ref{1} illustrates the behavior of $\mathcal{R}_{\mathrm{vac}}^{B,D}(E_{M},B)$ as a function of the normalized electric field $(eE_{M}/m_{0}^{2}$ for representative magnetic field strengths $eB/m_{0}^{2})$. In the weak-electric regime ($eE_{M} \ll m_{0}^{2}, eB$), the response is dictated by the leading Schwinger tunneling exponents of the lowest Landau levels, scaling as $\mathcal{R}_{\mathrm{vac}}^{B} \simeq [eB(m_{0}^{2}+eB)^{2}/8(eE_{M})^{3}]e^{-\pi(m_{0}^{2}+eB)/(eE_{M})}$ for scalar bosons and $\mathcal{R}_{\mathrm{vac}}^{D} \simeq [eBm_{0}^{4}/8(eE_{M})^{3}]e^{-\pi m_{0}^{2}/(eE_{M})}$ for Dirac fermions. Conversely, in the supercritical electric regime ($eE_{M}/m_{0}^{2} \gg eB/m_{0}^{2}, 1$), densely spaced Landau levels merge into a continuum, and both sectors converge to the universal four-dimensional saturation plateaus $1/(96\pi)$ and $1/(24\pi)$, respectively.

\begin{figure}
\centering
\includegraphics[{width=8.10cm}]{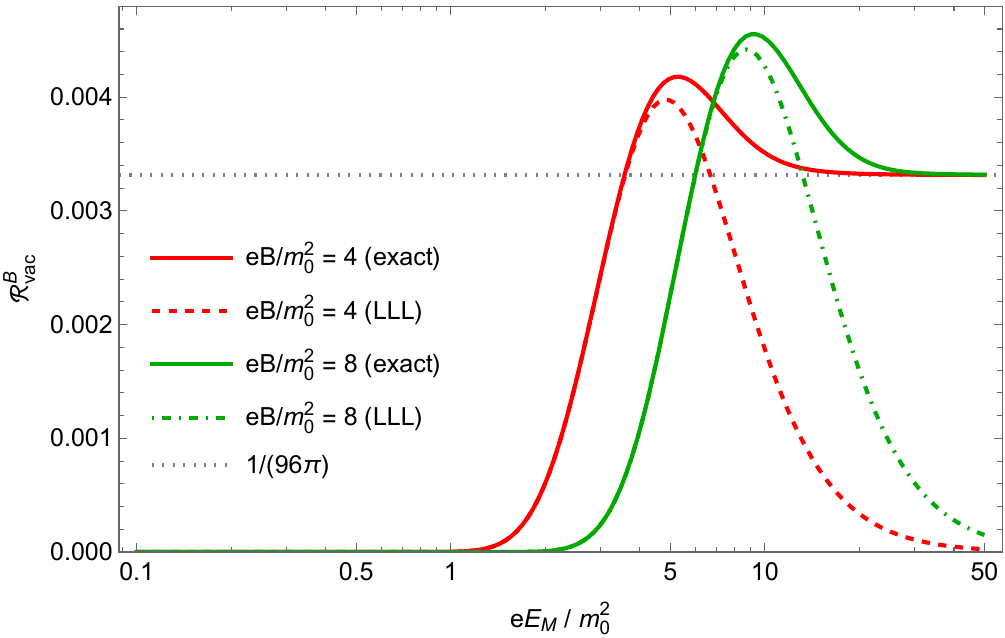}
\includegraphics[{width=8.10cm}]{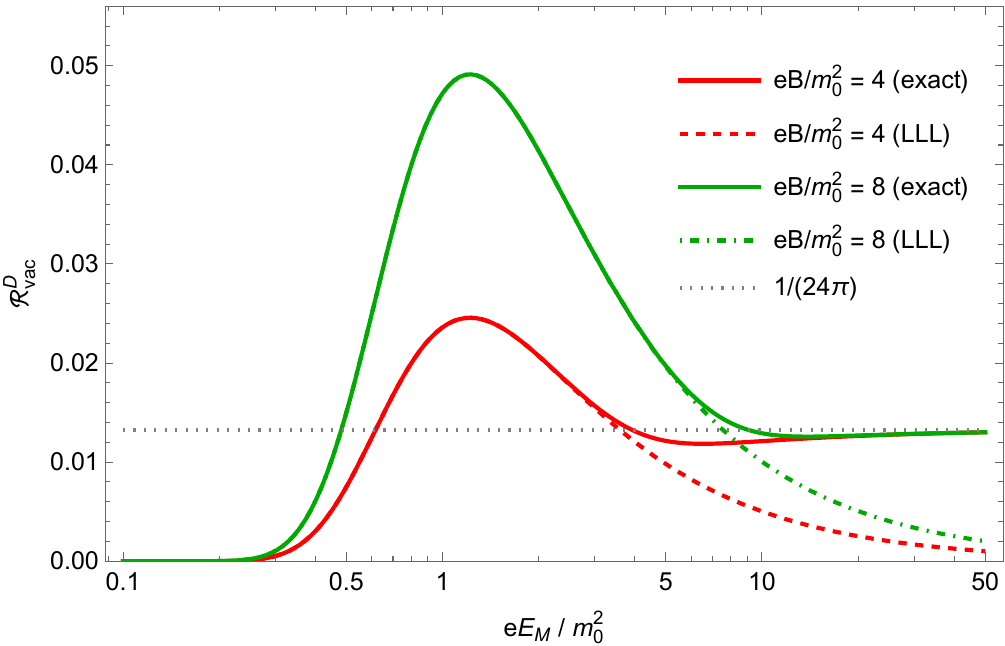} \\
\caption{Comparison between the exact Landau-level summation (solid curves) and the lowest-Landau-level (LLL, $l_\perp = 0$) approximation (dashed and dot-dashed curves) for $eB/m_0^2 = 4$ and $8$. (Left panel) Scalar bosons, where the LLL truncation captures the rising edge at $eE_M \sim eB$ but decays to zero once excited Landau levels begin to contribute. (Right panel) Dirac fermions, where the polarized LLL mode [Eq.~(\ref{eq:RvacD_LLL})] accurately reproduces the nonmonotonic peak centered at the magnetic-field-independent position $eE_{M,\mathrm{peak}}/m_0^2 = \pi/(2a) \approx 1.220$ as well as the intermediate $1+1$-dimensional scaling $\mathcal{R}_{\mathrm{vac}}^D \simeq B/(8\pi^2 E_M)$, before higher Landau levels restore the four-dimensional plateau $1/(24\pi)$ at large $eE_M/m_0^2$.}
\label{2}
\end{figure}

In contrast, in the strong-magnetic regime ($B\gg E_{M}$), the two sectors exhibit opposite behaviors controlled by their lowest Landau levels ($l_{\perp}=0$). For scalar bosons, the orbital zero-point energy $M_{B}^{2}(0)=m_{0}^{2}+eB$ raises the effective tunneling barrier and exponentially suppresses $\mathcal{R}_{\mathrm{vac}}^{B}$ below the $1/(96\pi)$ plateau. For Dirac fermions, however, the spin-magnetic coupling in the lowest Landau level ($l_{\perp}=0,\,\sigma_{B}=-1$) cancels the orbital zero-point energy, i.e., $M_{D}^{2}(0,-1)=m_{0}^{2}$, triggering effective dimensional reduction ($3+1 \to 1+1$) \cite{Gusynin1994,Gusynin1996,MiranskyShovkovy2015,CorreaPRD2025}:
\begin{equation}
\mathcal{R}_{\mathrm{vac}}^{D}(E_{M},B\gg E_{M}) \simeq \frac{eBm_{0}^{4}}{32(eE_{M})^{3}}\operatorname{csch}^{2}\!\left(\frac{\pi m_{0}^{2}}{2eE_{M}}\right). \label{eq:RvacD_LLL}
\end{equation}
As shown in Fig.~\ref{2}, Eq.~(\ref{eq:RvacD_LLL}) develops a pronounced nonmonotonic peak centered at $eE_{M,\mathrm{peak}}/m_{0}^{2}=\pi/(2a)\approx 1.220$, where $a\approx 1.288$ is the positive root of $2a\coth a=3$ with $a\equiv \pi m_{0}^{2}/(2eE_{M})$, reaching a peak height $\mathcal{R}_{\mathrm{vac}}^{D}\simeq 0.00614\,(eB/m_{0}^{2})$, which overtakes the four-dimensional plateau $1/(24\pi)\approx 0.01326$ for $eB/m_{0}^{2}\ge 2.16$. Across the intermediate window $1\ll eE_{M}/m_{0}^{2}\ll eB/m_{0}^{2}$, the function decays linearly with $B/E_{M}$ as $\mathcal{R}_{\mathrm{vac}}^{D}\simeq B/(8\pi^{2}E_{M})$ before higher Landau levels activate and restore the four-dimensional plateau $1/(24\pi)$ once $E_{M}$ overtakes $B$.
\section{Conclusions}
\label{sec:conclusions}

We have solved the covariant Klein-Gordon and Dirac Green's function equations in four-dimensional Euclidean space within a unified Ritus-Schwinger framework to obtain exact four-dimensional momentum-space proper-time propagators and renormalized one-loop effective Lagrangians for charged spin-$0$ and spin-$1/2$ fields in collinear electric and magnetic backgrounds. By adopting a strictly real Euclidean gauge potential that preserves standard Hermite eigenfunctions across both longitudinal and transverse sectors and executing the double Laguerre-polynomial resummation over oscillator and Landau states, we derived closed-form two-point functions factored by the Schwinger phase $\Phi_{\mathrm{tot}}(u,u') \equiv \Phi_\parallel + \Phi_\perp$. 

Evaluating the propagators in the coincidence limit $u\rightarrow u^{\prime}$, where $\Phi_{\mathrm{tot}}(u,u)=0$, yields a structure compatible with the momentum-space chiral-condensate framework discussed in Ref.~\cite{CorreaPRD2023} and provides the renormalized effective Lagrangians as explicit functions of $E_M$ and $B$ upon mass integration. 

Continuing analytically to physical Minkowski spacetime ($E\rightarrow -iE_{M}$), we demonstrated that transverse Landau quantization resolves the nonlinear vacuum response function $\mathcal{R}_{\mathrm{vac}}^{B,D}(E_{M},B)$ into elementary level-by-level inverted thermal-form functions governed by Unruh-inspired effective scales $T_{\mathrm{eff}}=2T_{U}$. Finally, we showed that lowest-Landau-level dimensional reduction induces a nonmonotonic vacuum-response peak in the Dirac sector that exceeds the four-dimensional saturation plateau $1/(24\pi)$ before relaxing back to it at supercritical electric fields.

\appendix*
\section{Spinor Trace of the Combined-Field Propagator Kernel}

Let $\mathcal{M}(p,S)$ denote the $4\times 4$ spinor matrix factor inside Eq.~(\ref{eq:S_final}):
\begin{align}
\mathcal{M}(p,S) &= \big\{ i\slashed{p} - im_0 - \Gamma_{\tau z}\tanh(\omega_E S) - \Gamma_{xy}\tanh(\omega_B S) \big\} \nonumber\\
&\quad \times \big[\mathbb{I}_4 - \Sigma_E\tanh(\omega_E S)\big] \big[\mathbb{I}_4 - \Sigma_B\tanh(\omega_B S)\big],
\label{eq:M_def}
\end{align}
where $\Gamma_{\tau z} \equiv \gamma_\tau p_z - \gamma_z p_\tau$ and $\Gamma_{xy} \equiv \gamma_x p_y - \gamma_y p_x$. Expanding the product of the two diagonal spin factors gives
\begin{align}
\big[\mathbb{I}_4 - \Sigma_E\tanh(\omega_E S)\big] \big[\mathbb{I}_4 - \Sigma_B\tanh(\omega_B S)\big] &= \mathbb{I}_4 - \Sigma_E\tanh(\omega_E S) - \Sigma_B\tanh(\omega_B S) \nonumber\\
&\quad + \Sigma_E\Sigma_B \tanh(\omega_E S)\tanh(\omega_B S).
\label{eq:Sigma_prod}
\end{align}
From Eq.~(\ref{eq:Sigma_defs}), the diagonal matrices $\Sigma_E = \mathrm{diag}(-1, 1, 1, -1)$, $\Sigma_B = \mathrm{diag}(-1, 1, -1, 1)$, and $\Sigma_E\Sigma_B = \mathrm{diag}(-1, -1, 1, 1)$ are all traceless, $\mathrm{Tr}(\Sigma_E) = \mathrm{Tr}(\Sigma_B) = \mathrm{Tr}(\Sigma_E\Sigma_B) = 0$, so the mass term contributes $\mathrm{Tr}(-im_0\mathbb{I}_4) = -4im_0$. Furthermore, $\mathcal{V}(p,S) \equiv i\slashed{p} - \Gamma_{\tau z}\tanh(\omega_E S) - \Gamma_{xy}\tanh(\omega_B S)$ is a linear combination of the Euclidean Dirac matrices (\ref{eq:gammas}), which are strictly off-diagonal in $2\times 2$ block form \cite{CorreaAOP2026}. Right-multiplying any off-diagonal $2\times 2$ block matrix by the diagonal matrices $\mathbb{I}_4$, $\Sigma_E$, $\Sigma_B$, or $\Sigma_E\Sigma_B$ preserves the vanishing of the diagonal blocks, ensuring $\mathrm{Tr}[\mathcal{V}(p,S)] = \mathrm{Tr}[\mathcal{V}(p,S)\Sigma_E] = \mathrm{Tr}[\mathcal{V}(p,S)\Sigma_B] = \mathrm{Tr}[\mathcal{V}(p,S)\Sigma_E\Sigma_B] = 0$. Consequently,
\begin{equation}
\mathrm{Tr}\big[\mathcal{M}(p,S)\big] = -4im_0.
\label{eq:TrM_final}
\end{equation}
\begin{acknowledgments}
E.~B.~S.~Corr\^ea and M.~G.~Lima thank Prof.\ Carlos Farina for bringing this fascinating subject to our attention during his graduate course at the Federal University of Rio de Janeiro (UFRJ) in 2013.
\end{acknowledgments}

\end{document}